\documentclass[aps,reprint,prd,superscriptaddress,nofootinbib,amsmath,amssymb]{revtex4-2}

\usepackage[utf8]{inputenc}
\usepackage{amsfonts}
\usepackage{xcolor}
\usepackage{verbatim}
\usepackage{mathrsfs}
\usepackage[colorlinks=true,citecolor=blue]{hyperref}
\usepackage{orcidlink}

\def\rd{{\rm d}}
\def\ri{{\rm i}}
\def\tt{{\tilde{t}}}
\def\tp{{\tilde{\phi}}}
\def\sP{\mathscr{P}}
\def\sQ{\mathscr{Q}}
\def\sM{\mathscr{M}}
\def\sF{\mathscr{F}}
\def\sG{\mathscr{G}}
\def\sH{\mathscr{H}}
\def\sL{\mathscr{L}}

\begin{document}

\title{Duality invariant deformations of cylindrical black holes}

\author{Eloy \surname{Ay\'{o}n-Beato}\,\orcidlink{0000-0002-4498-3147}}
\email[]{eloy.ayon-beato@cinvestav.mx}
\affiliation{Departamento de F\'{i}sica, Cinvestav, Av.~IPN 2508, 07360, CDMX, M\'exico}

\author{Daniel \surname{Flores-Alfonso}\,\orcidlink{0000-0001-7866-3531}}
\email[]{dafa@azc.uam.mx}
\affiliation{Departamento de Ciencias B\'asicas, Universidad Aut\'onoma Metropolitana -- Azcapotzalco, Avenida
San Pablo 420, Colonia Nueva El Rosario, Azcapotzalco 02128, Ciudad de M\'exico, Mexico}

\author{Mokhtar \surname{Hassaine}\,\orcidlink{0009-0003-3159-5916}}
\email[]{hassaine@inst-mat.utalca.cl}
\affiliation{Instituto de Matem\'{a}ticas (INSTMAT), Universidad de Talca, Casilla 747, Talca 3460000, Chile}

\begin{abstract}
A purely geometric dyonic extension of the Kerr-Schild ansatz has recently been  developed. In this work, we explore this construction in the context of  General Relativity coupled to nonlinear electrodynamics. Owing to  the high level of difficulty involved in describing spinning nonlinearly charged configurations, we focus on the simpler setting of cylindrical symmetry. We consider a two-parameter duality invariant theory which interpolates between the Born-Infeld and ModMax electrodynamics, motivated in $T\bar{T}$-deformations of Maxwell theory. As a first step, we determine  all stationary cylindrical geodesic null congruences on AdS spacetime, a kin to the symmetric refinements of the Kerr theorem. Using this result, the dyonic Kerr-Schild ansatz leads uniquely to a new nonlinearly charged rotating black hole with cylindrical horizon. In a second part, we consider an alternative approach proposed by Garc\'{\i}a, which has proven particularly effective in the study of rotating black holes in nonlinear electrodynamics. The central idea is to construct a null tetrad aligned with the common eigenvectors of the electromagnetic fields. Using this framework, we independently recover the same cylindrically symmetric nonlinearly charged black hole solution.
\end{abstract}

\maketitle

\section{Introduction}

Topological black holes, namely black holes with non-spherical horizon topology, have attracted considerable attention over the past years~\cite{Friedman:1993ty,Shapiro:1995rr,Aminneborg:1996iz,Smith:1997wx,Birmingham:1998nr, Emparan:2001wn}. In standard General Relativity, the only known vacuum solution representing a rotating topological black hole was found by Lemos~\cite{Lemos:1994xp}. This solution requires the introduction of a negative cosmological constant in order to bypass the Hawking horizon topology theorem \cite{Hawking:1971vc}. The Lemos spacetime is completely characterized by its mass and angular momentum, similar to its spherical counterpart the Kerr-Anti-de Sitter (AdS) black hole~\cite{Carter:1968ks}. Nevertheless, due to the absence of  an axis of symmetry it also shares important features with  the BTZ black hole~\cite{Banados:1992wn}. Indeed, the solution can be understood as a boosted version of a static solution with trivial topology, evoking a familiar mechanism of the $2+1$ dimensional spinning solutions. A charged rotating topological black hole was later found by Lemos and Zanchin in four-dimensional spacetime~\cite{Lemos:1995cm} and subsequently extended in higher dimensions~\cite{Awad:2002cz}. This last result is quite remarkable since no analogous family of solutions is presently known for spherical horizon topology. In other words, finding the higher-dimensional generalization of the Kerr-Newman \cite{Newman:1965my} solution remains an open problem up to now.

A closely related problem concerns the construction of rotating black hole solutions  supported by  nonlinear electrodynamics (NLE). The first such generalization of the Kerr-Newman solution~\cite{Newman:1965my} was only recently found by Garc\'{\i}a in~\cite{Garcia-Diaz:2021bao,*DiazGarcia:2022jpc}. In that work, a Lagrangian formulation was used to describe the matter content, and an approach was proposed to successfully deal with the integrability conditions of the constitutive relations, giving rise to explicit forms for the metric and electromagnetic fields. However, the involved Lagrangian can only be provided implicitly. Fortunately, by employing a Legendre dual formulation~\cite{Salazar:1987ap} the underlying theory has been written down explicitly as well in~\cite{Ayon-Beato:2022dwg}. In the same vein, a second implicit solution was recently found in~\cite{Galindo-Uriarte:2024rgy}. Despite this remarkable progress, a systematic procedure capable of extending the Garc\'{\i}a approach to other nonlinear theories is still lacking. 

In contrast, nonlinearly charged versions of the Lemos black hole have been known from much earlier~\cite{Dehghani:2006em}. In the present work, we use such cylindrical black holes to test recently developed strategies in the context of nonlinear electrodynamics. We begin with the dyonic extension of the classical Kerr-Schild transformation proposed in~\cite{Ayon-Beato:2025ahb}. Then, we reconsider the mentioned approach that was successful for nonlinearly charging the Kerr black hole~\cite{Garcia-Diaz:2021bao,*DiazGarcia:2022jpc}. As a testbed for implementing these methods, we focus on the two-parameter Born-Infeld-ModMax theory~\cite{Bandos:2020jsw}. Which has attracted considerable attention in recent years  in quantum field theory due to its relation to $T\bar{T}$-deformations. To  further elaborate on this last point, we recall that conformal invariance plays a major role in field theory. For instance, it would seem that any QFT is a RG flow between UV and IR conformal field theories. Usually, in this scenario one considers relevant or marginal deformations. A specific exactly solvable irrelevant type known as $T\bar{T}$-deformation, have been heavily studied in recent years~\cite{Zamolodchikov:2004ce,Smirnov:2016lqw}. This approach deforms a free theory using its energy-momentum tensor and introducing a dimensionful parameter. A well-known illustration of this mechanism is provided by the $T\bar{T}$ deformation of a free massless scalar field theory, which leads to the Nambu–Goto action for the string~\cite{Cavaglia:2016oda}. The same idea can be extended to gauge theories: when applied to Maxwell electrodynamics, the deformation yields the Born–Infeld theory as an effective nonlinear completion~\cite{Conti:2018jho,Born:1934gh}.

Advances in $T\bar{T}$-deformations and nonlinear electrodynamics~\cite{Bandos:2020jsw,Babaei-Aghbolagh:2022uij} have led to the definition of a new deformation dubbed root-$T\bar{T}$, constructed with a marginal operator using the energy-momentum tensor ~\cite{Ferko:2022cix}. This deformation introduces a dimensionless parameter and when applied to a seed CFT it generates a one-parameter family of conformal theories. When applied to Maxwell theory, this procedure yields ModMax nonlinear conformal electrodynamics~\cite{Bandos:2020jsw}. Since Maxwell theory and in particular its energy-momentum tensor are invariant under duality transformations \cite{Ayon-Beato:2024vph}, it follows that both deformations inherit this symmetry and produce duality-invariant theories. It is very well-known that this is of course the case for the Born-Infeld and ModMax theories. In addition, it can be rigorously deduced that ModMax is the unique nonlinear extension of Maxwell theory which is simultaneously conformal and duality invariant~\cite{Ayon-Beato:2024vph}.

The Born-Infeld and ModMax electrodynamics can be interpolated into a single two-parameter duality invariant theory~\cite{Bandos:2020jsw}. From the perspective of Maxwell deformations this fact reflects that it is possible to apply a $T\bar{T}$-deformation to ModMax theory or a root-$T\bar{T}$-deformation to Born-Infeld theory. In this paper, we couple this Born-Infeld-ModMax theory to General Relativity and successfully search for its Lemos-type rotating black hole solutions.

In Section II, we briefly review the Born–Infeld–ModMax theory in the Pleba\'nski formulation of NLE. Section III is devoted to the construction of the dyonic Kerr–Schild ansatz and the derivation of the stationary cylindrical null congruences on AdS spacetime. In addition, we obtain the corresponding rotating black hole solutions and analyze their main geometric and electromagnetic features. Section IV presents an alternative derivation based on the alignment (null tetrad) method, allowing for an independent construction of the same solution. Key properties of the theory as duality invariance and the associated constitutive relations are left for this section, since this formulation is more appropriate to discussing them. In the last section, we summarize our results and discuss possible extensions.

\section{Born-Infeld-ModMax Theory}

To construct black holes charged by Born-Infeld ModMax fields we follow the Pleba\'nski formulation~\cite{Plebanski:1970} and describe nonlinear electrodynamics using the action principle
\begin{equation}\label{eq:EH}
S[g,A,P]=\int\rd^4x\sqrt{-g}\left(\frac{R-2\Lambda}{2\kappa}-\frac1{4\pi}\sL\right), 
\end{equation}
where
\begin{equation}
    \sL = \frac{1}{2}F_{\mu\nu}P^{\mu\nu}-{\sH}(\sP,\sQ).
\end{equation}
Generally, the Legendre structural function $\sH$ depends on the two Lorentz scalars~\cite{Born:1934gh}
\begin{equation}
    \sP+\ri\sQ=\frac{1}{4}P_{\mu\nu}P^{\mu\nu}+\frac{\ri}{4}P_{\mu\nu}\star P^{\mu\nu}.
\end{equation}
Notice that action \eqref{eq:EH} is a functional of the metric $g_{\mu\nu}$, the gauge potential $A_{\mu}$, and the antisymmetric tensor $P^{\mu\nu}$. Consequently, it is compatible with Faraday equation
\begin{equation}
    \rd F = 0, \label{eq:Faraday}
\end{equation}
by construction, as per the definition of the gauge potential $F=\rd A$. Whereas, variation with respect to the vector potential yields the Maxwell equation
\begin{equation}
    \rd \star P = 0. \label{eq:Maxwell}
\end{equation}
Constitutive equations relating the two electromagnetic tensors are also encoded into the action functional, as variation with respect to $P^{\mu\nu}$ yields
\begin{equation} \label{eq:CR}
 F_{\mu\nu}={\sH}_{\sP}P_{\mu\nu} + {\sH}_{\sQ}\star P_{\mu\nu}.
\end{equation}
In the equation above, subindices of $\sH$ indicate partial differentiation, e.g.\ ${\sH}_{\sP}={\partial\sH}/{\partial\sP}$. Moreover, the Einstein field equations are
\begin{equation}
    G_{\mu\nu}+\Lambda g_{\mu\nu} = \kappa T_{\mu\nu}
\end{equation}
with the energy-momentum tensor given by
\begin{equation}
4\pi T_{\mu\nu} = F_{\mu\alpha}{P_{\nu}}^{\alpha}
- g_{\mu\nu}\left( \frac12F_{\alpha\beta}P^{\alpha\beta} - {\sH} \right). \label{eq:TEmunu}
\end{equation}

As has been previously emphasized \cite{Ayon-Beato:2024vph}, in direct analogy with the Faraday equation \eqref{eq:Faraday} let us define a vector potential $A^{*}$ such that $\star P=\rd A^{*}$. The local existence of this potential is guaranteed by Maxwell equation \eqref{eq:Maxwell}. In light of this, any solution to NLE as described by action \eqref{eq:EH} is understood as a pair of vector potentials $(A, A^{*})$ satisfying the constitutive relation \eqref{eq:CR}, where the nonlinearity that characterizes each specific electrodynamics is contained. This is the approach we will adopt here.

The precise structural function specifying the Born-Infeld-ModMax theory is
\begin{subequations}\label{eq:BIMM}{\small
\begin{equation}
{\sH}(\sP,\sQ) = b^2\Biggl(1
-\sqrt{1-\frac2{b^2}{\sH}_\text{MM}(\sP,\sQ)-\frac{\sQ^2}{b^4}}\Biggr),
\end{equation}}%
where
\begin{equation}
{\sH}_\text{MM}(\sP,\sQ) = \cosh\gamma\sP+\sinh\gamma\sqrt{\sP^2+\sQ^2},
\end{equation}
\end{subequations}
corresponds in turn to the structural function of ModMax electrodynamics \cite{Bandos:2020jsw}. In fact, the latter theory is recovered in the conformal limit $b\to\infty$, and it has been intensely investigated since its fairly recent discovery~\cite{Escobar:2021mpx,Nastase:2021ffq,Ferko:2022iru,Babaei-Aghbolagh:2022leo,Tahamtan:2023tci,Ayon-Beato:2024vph,Babaei-Aghbolagh:2024hti,Barrientos:2024umq,Correa:2024qej,Bokulic:2025usc,Bokulic:2025ucy,Corral:2025npd}. 
Moreover, the renowned Born-Infeld theory~\cite{Born:1934gh} is obtained for the value $\gamma=0$. Of course, when both of these choice are made simultaneously we recover Maxwell theory ${\sH}_\text{M}(\sP,\sQ)=\sP$.

\section{The Kerr-Schild Approach}

It has recently been shown that the dyonic Kerr-Newman black hole is derived straightforwardly from a symmetric refinement of the Kerr theorem in combination with a new geometric extension of the classical Kerr-Schild transformation~\cite{Ayon-Beato:2025ahb}. As in the standard case, the spacetime metric is written as the deformation of a seed background $g^{(0)}$ by
\begin{subequations}\label{eq:dyonicKS}
\begin{equation}
        g = g^{(0)} + 2S\ell \otimes\ell,
\end{equation}
where $\ell$ is a shear-free and geodesic null vector and $S$ describes a scalar profile. However, the electromagnetic potential is extended as
\begin{equation}
        A = -S_\text{e}\ell +S_\text{m}\ell^{*},
\end{equation}
with $\ell^{*}$ being a sort of Poincar\'e dualization of $\ell$, see~\cite{Ortin:2004ms}. 
\end{subequations}

This strategy was successfully extended in \cite{Ayon-Beato:2025ahb} to derive also the dyonic Kerr-Newman-(A)dS black hole from an AdS seed metric. This was achieved by considering a stationary and axisymmetric ansatz based on a specific shear-free geodesic null congruence provided long ago by Carter~\cite{Carter:1972,*Carter:2009nex}. 

Motivated by these results, we propose studying a symmetric refinement of the Kerr theorem on anti-de Sitter space instead of flat spacetime. In particular, we determine the most general stationary cylindrical shear-free geodesic null congruence on AdS.

We start by writing the AdS metric in Poincar\'e like coordinates
\begin{equation} \label{eq:AdS}
    \rd s^2_{0} = -\frac{r^2}{l^2}\rd t^2 + \frac{l^2}{r^2}\rd r^2 + r^2\rd \phi^2 + \frac{r^2}{l^2} \rd z^2,
\end{equation}
for which stationarity is realized by the Killing vector $k=\partial_t$ and cylindrical symmetry by the commuting vector fields $m=\partial_\phi$ and $n=\partial_z$. Notice that cyclic symmetry requires the identification $\phi\sim\phi+2\pi$ which consequently prevents most local isometries from giving way to global Killing vector fields \cite{Ayon-Beato:2004ehj}. Moreover, the Killing vector $m$ has an empty fixed point set meaning that there is no axis of symmetry. This is complemented by the vector field $n$ which determines a distinguished direction due to translational symmetry. 

Our next step is to consider every vector field tangent to a congruence compatible with these symmetries, namely
\begin{equation}
    \ell = \ell_t(r)\rd t + \ell_r(r)\rd r + \ell_\phi(r)\rd \phi + \ell_z(r)\rd z.
\end{equation}
The geodesic equation $\ell^{\alpha}\nabla_{\alpha}\ell_\beta=0$ for these congruences is
\begin{align}
&\frac{1}{l^2}\left[r^2\ell_r\ell_r'+r\ell_r^2+\frac{l^4}{r^3}(\ell_t^2-l^{-2}\ell_\phi^2-\ell_z^2)\right]\rd r\notag\\
&+\frac{r^2}{l^2}\ell_r (\ell_t'\rd t+\ell_\phi'\rd\phi+\ell_z'\rd z)=0.
\end{align}
As is well known, the covariant components of $\ell$ along Killing fields are the conserved canonical momenta corresponding to the involved cyclic variables of the geodesic Lagrangian. This is precisely the information encoded in the last three equations above. The remaining equation for $\ell_r$ is merely a consequence of the others modulo the null condition $\ell_\mu\ell^\mu=0$, thanks to the identity $l^\mu \nabla_\mu (l_{\nu} l^{\nu}) = 2 l^{\nu} l^\mu \nabla_{\mu} l_{\nu}$. Additionally, some of the constant components can be conveniently fixed. First, $\ell_z$ can be set to zero by means of a Lorentz boost in the $z$-direction
\begin{equation}
t\mapsto\frac{t+\beta z}{\sqrt{1-\beta^2}}, \qquad z\mapsto\frac{z+\beta t}{\sqrt{1-\beta^2}},
\end{equation}
with $\beta=\ell_z/\ell_t=\text{const.}$, that leaves invariant the AdS metric \eqref{eq:AdS}. Second, the component $\ell_t$ should be nontrivial for a null vector, but can be fixed to any nonvanishing value by exploiting the scaling freedom of the affine parameter: denoting $\ell_\phi=-a$, we choose 
\begin{equation}
\ell_t=\Xi\equiv\sqrt{1+a^2/l^2}.
\end{equation}
The simplest scenario occurs when $\ell_r$ vanishes, then the resulting congruence is trivial and gives rise to an stationary cylindrical AdS wave via the Kerr-Schild transformation \cite{Ayon-Beato:2025ahb}. Thus, moving forward we consider the nontrivial case where $\ell_r\neq0$, whose value is determined from the null condition as
\begin{equation}
\ell_r = \frac{l^2}{r^2}.
\end{equation}
The emerging null congruence is not only geodesic, but automatically shear-free. Which is to say, the most general nontrivial shear-free and geodesic null congruence on an AdS space of radius $l$, that is compatible with stationarity and cylindrical symmetry has tangent vector
\begin{equation} \label{eq:ell}
 \ell = \Xi\rd t + \frac{l^2}{r^2}\rd r - a \rd\phi, 
\end{equation}
which is specified by a single parameter $a$,  modulating the conservation of angular momentum along the geodesic motion due to the presence of cyclic symmetry, cf.~\cite{Ayon-Beato:2015nvz,Ayon-Beato:2025owr}. 

What now remains in order to complete the dyonic Kerr-Schild ansatz~\eqref{eq:dyonicKS} is to determine the vector field $\ell^{*}$ from the previous congruence. To construct it, we first point out that for the AdS metric \eqref{eq:AdS} the vector field \eqref{eq:ell} satisfies
\begin{equation}
    \rd\star\rd\left(\frac{1}{r}\ell\right)=0.
\end{equation}
From the Poincar\'e lemma, it follows that this closedness identity implies the following local exactness, involving a potential one-form
\begin{equation}
    \star\rd\left(\frac{1}{r}\ell\right)=\rd \left(\frac{z}{l}\ell^{*}\right),
\end{equation}
which is determined as
\begin{equation}
    \ell^{*} = \frac{a}{l^2}\rd t -\Xi \rd\phi+\frac{l}{z}\rd f.
\end{equation}
being $f(x^{\mu})$ an arbitrary spacetime function. This process should be compared to the Poincar\'e dualization of~\cite{Ortin:2004ms}.

Thus, the stationary cylindrical Kerr-Schild ansatz for the metric is
\begin{subequations}\label{eq:ansatz}
\begin{align}
\rd s^2 &= -\frac{r^2}{l^2}\rd t^2 + \frac{l^2}{r^2}\rd r^2 + r^2\rd \phi^2 + \frac{r^2}{l^2}\rd z^2\notag\\ 
&\phantom{=}\ 
+ 2S(r)\left(\Xi\rd t + \frac{l^2}{r^2}\rd r - a \rd\phi\right)^2,
\end{align}
while, the dyonic ansatz for the vector potentials is
\begin{align}
A &= -S_\text{e}(r,z)\left(\Xi\rd t + \frac{l^2}{r^2}\rd r - a \rd\phi\right) \notag\\
&\phantom{=}\
+S_\text{m}(r,z)\left(\frac{a}{l^2}\rd t -\Xi \rd\phi+\frac{l}{z}\rd f\right),\\
A^{*} &= S^{*}_\text{m}(r,z)\left(\Xi\rd t + \frac{l^2}{r^2}\rd r - a \rd\phi\right) \notag\\
&\phantom{=}\
+S^{*}_\text{e}(r,z)\left(\frac{a}{l^2}\rd t -\Xi \rd\phi+\frac{l}{z}\rd f\right).
\end{align}
\end{subequations}
Notice that the vector potentials are not cylindrically symmetric as the metric, since the profiles of the former involves a $z$-dependence. Traditionally, the Kerr-Schild ansatz requires imposing on the potentials the same symmetries present in the metric \cite{Ayon-Beato:2015nvz,Ayon-Beato:2025ahb}. However, for cylindrical configurations this is an excessive demand because it only leads to purely electric configurations. Since we are dealing here with duality invariant electrodynamics, it is essential to generalize the ansatz slightly in order to incorporate the dyonic configurations that these theories naturally admit.

For stationary-cyclic fields, $\pounds_kF=0=\pounds_mF$, the Faraday equations imply that $\rd[F(k,m)]=0$. While, the Maxwell equations lead to $\rd[\star P(k,m)]=0$ since it also holds that $\pounds_k\star P=0=\pounds_m\star P$. Direct calculation shows that these constants are vanishing for our ansatz~\eqref{eq:ansatz}, namely 
\begin{equation}
    F(k,m) = 0 = \star P(k,m).
\end{equation}
Furthermore, in order for the constitutive relations~\eqref{eq:CR} to be satisfied it follows that the following components should also vanish
\begin{equation}
    P(k,m) = 0 = \star F(k,m).
\end{equation}
Which for ansatz \eqref{eq:ansatz} entail that
\begin{align}
0=P(k,m) &= l^2\biggl[\frac{1}{l}\partial_z S^{*}_\text{m} - \frac{\Delta}{r^2}\partial_r\left(\frac{S^{*}_\text{e}}{z}\right)\partial_zf \notag \\
&\phantom{=}\
-\partial_z\left(\frac{S^{*}_\text{e}}{z}\right)\left(2S\ell(f)-\frac{r^2}{l^2}\partial_rf\right)\biggr],
\end{align}
together with
\begin{align}
0=\star F(k,m) &= l^2\biggl[\frac{1}{l}\partial_z S_\text{e} + \frac{\Delta}{r^2}\partial_r\left(\frac{S_\text{m}}{z}\right)\partial_zf \notag \\
&\phantom{=}\
+\partial_z\left(\frac{S_\text{m}}{z}\right)\left(2S\ell(f)-\frac{r^2}{l^2}\partial_rf\right)\biggr],
\end{align}
must both be satisfied, where we have made the useful definition $\Delta = r^4/l^2-2r^2S(r)$. For arbitrary functions $f$ the only possibility is for
\begin{equation}
    \partial_z\left(\frac{S^{*}_\text{e}}{z}\right)=0=\partial_r\left(\frac{S^{*}_\text{e}}{z}\right),
\end{equation}
and
\begin{equation}
    \partial_z\left(\frac{S_\text{m}}{z}\right)=0=\partial_r\left(\frac{S_\text{m}}{z}\right),
\end{equation}
to be fulfilled. Therefore, the profiles along the dualized contribution are completely determined as $S^{*}_\text{e}=qz/\Xi$ and $S_\text{m}=pz/\Xi$, where we have fixed the integration constants as such for later convenience. At the same time, the profiles along $\ell$ are restricted to be $S_\text{e}=S_\text{e}(r)$ and $S^{*}_\text{m}=S^{*}_\text{m}(r)$. With these profiles it is now evident that the arbitrary functions $f$ can be gauged away in the gauge potential by $A\mapsto A-\rd(plf/\Xi)$, and similarly $A^{*}\mapsto A^{*}-\rd(qlf/\Xi)$. Furthermore, the resulting field strengths are fully cylindrically symmetric.

Under these constraints on the electric and magnetic profiles, the complete constitutive relations~\eqref{eq:CR} now reduce to simply
\begin{subequations}
\begin{align}
\sH_{\sP} \frac{\rd S^{*}_\text{m}}{\rd r} + \sH_{\sQ}\frac{ql}{\Xi r^2} - \frac{pl}{\Xi r^2}&=0, \\
\sH_{\sP}\frac{ql}{\Xi r^2} - \sH_{\sQ}\frac{\rd S^{*}_\text{m}}{\rd r}-\frac{\rd S_\text{e}}{\rd r}&=0,
\end{align}
\end{subequations}
for any nonlinear electrodynamics. For the Born-Infeld-ModMax case~\eqref{eq:BIMM} it is immediately determined that 
\begin{subequations}\label{eq:CR2Ss}
\begin{align}
\frac{\rd S^{*}_\text{m}}{\rd r} &=\frac{e^{-\gamma}pl/\Xi}{\sqrt{r^4+e^{-\gamma}(p^2+q^2)l^2/\Xi^2b^2}}, \\
\frac{\rd S_\text{e}}{\rd r}&=\frac{e^{-\gamma}ql/\Xi}{\sqrt{r^4+e^{-\gamma}(p^2+q^2)l^2/\Xi^2b^2}}.
\end{align}
\end{subequations}

For our stationary-cylindrical metric ansatz the Frobenius integrability conditions are satisfied, i.e., 
\begin{equation}
    k\wedge m \wedge \rd k = 0 = k\wedge m \wedge \rd m.
\end{equation}
This indicates that the spacetime is circular and that there exist Boyer-Lindquist-type coordinates where such a feature is manifest~\cite{Boyer:1966qh}. Thus, by defining
\begin{subequations} \label{eq:BoyerLindquist}
\begin{align}
    \tilde{t} &= t - \int\frac{2l^2\Xi S(r)}{\Delta}\rd r, \\\tilde{\phi} &= \phi - \int \frac{2aS(r)}{\Delta}\rd r,
\end{align}
\end{subequations}
the metric now takes the form
\begin{subequations}\label{eq:sol}
\begin{align} \label{eq:BLmetric}
 \rd s^2=&-\frac{\Delta}{r^2}(\Xi\rd\tt-a\rd\tp)^2 + \frac{r^2\rd r^2}{\Delta}+\frac{r^2}{l^2}\rd z^2 \notag\\
 &+ r^2\left(\frac{a}{l^2}\rd\tt-\Xi\rd\tp\right)^2.
\end{align}
While the vector potentials read
\begin{align}
    A &= -S_\text{e}(r)\left(\Xi\rd\tt-a\rd\tp\right)+\frac{pz}{\Xi}\left(\frac{a}{l^2}\rd\tt-\Xi\rd\tp\right),\\
    A^{*} &= S^{*}_\text{m}(r)\left(\Xi\rd\tt-a\rd\tp\right)+\frac{qz}{\Xi}\left(\frac{a}{l^2}\rd\tt-\Xi\rd\tp\right),
\end{align}
after we have removed all pure gauge contributions to them and where
\begin{align}
    S_\text{e}(r) &= \int \frac{e^{-\gamma}ql/\Xi}{\sqrt{r^4+e^{-\gamma}(p^2+q^2)l^2/\Xi^2b^2}} \rd r,\\
    S^{*}_\text{m}(r) &= \int \frac{e^{-\gamma}pl/\Xi}{\sqrt{r^4+e^{-\gamma}(p^2+q^2)l^2/\Xi^2b^2}} \rd r. 
\end{align}
Moreover, the Einstein equations establish that 
\begin{align}
\Delta &= \frac{r^4}{l^2}-mr +\frac{\kappa e^{-\gamma}(q^2+p^2)l^2\,r}{8\pi\Xi^2}\notag\\
&\phantom{=}\
\times\int\frac{-2}{r^2+\sqrt{r^4+e^{-\gamma}(p^2+q^2)l^2/\Xi^2b^2}}\rd r.
\end{align}
\end{subequations}

Let us remark that since the Born-Infeld-ModMax theory is duality invariant our solution is closely related to the large class of spacetimes studied in~\cite{Salazar:1987ap}. The static version of our solution, $a=0$, is a straightforward special case of the class reported therein. Moreover, our general solution is locally isometric to the static case but both spacetimes are globally inequivalent, cf.~\cite{Martinez:1999qi}. Furthermore, when $\gamma=0=a$ our solution becomes the static Born-Infeld charged planar black hole of ~\cite{GarciaD:1984xrg}.

Another interesting special case is the conformal limit, when $b\to\infty$, which yields a cylindrical ModMax charged black hole. If one considers the purely electric case, $p=0$, then the black hole reported in~\cite{Bakhtiarizadeh:2023mhk} is recovered. However, for this case the second invariant becomes $\sQ=0$ causing the constitutive relations to become linear. In other words, such a solution corresponds to a Lemos-Zanchin black hole with an effective coupling constant given by the ModMax parameter. Such degeneracy has also been observed for static black holes, unless they are dyonic. This particular subtlety of the theory has been commented on in the literature before~\cite{Flores-Alfonso:2020euz,BallonBordo:2020jtw,Flores-Alfonso:2020nnd,Barrientos:2022bzm,Ayon-Beato:2024vph,Barrientos:2026dju}.

Recall that the Faraday~\eqref{eq:Faraday} and Maxwell~\eqref{eq:Maxwell} equations imply the conservation of magnetic and electric flux, respectively. In fact, the integration constants above $p$ and $q$ are related to them and define the standard electromagnetic charges by way of the following integrals
\begin{equation}
    p=\frac{1}{\text{Vol}(\Omega)}\int_{\Omega} F,
    \qquad \text{and} \qquad
    q=\frac{1}{\text{Vol}(\Omega)}\int_{\Omega} \star P.
\end{equation}
Here integration is taken over the boundary at infinity, $\Omega=\partial \Sigma$, of some constant time hypersurface $\Sigma$.
On the other hand, since the black hole is stationary and cyclic we also expect it to have mass and angular momentum. We calculate both of these conserved charges by using the successful off-shell formalism introduced in~\cite{Kim:2013zha}, see also \cite{Gim:2014nba,Ayon-Beato:2015jga,Bravo-Gaete:2015xea,BravoGaete:2017dso,Ayon-Beato:2019kmz}, obtaining
\begin{equation}
    M=\frac{\text{Vol}(\Omega)}{2\kappa\, l} (3\Xi^2-1)m,
\end{equation}
for the mass and
\begin{equation}
    J=\frac{3\text{Vol}(\Omega)}{2\kappa\, l} \Xi a m,
\end{equation}
for the angular momentum. Notice that these results are consistent with the findings of~\cite{BravoGaete:2017dso}.

\section{The Alignment Approach}

In this section, we provide an alternative derivation of the black hole solution constructed above. This approach is based on the derivation of the first nonlinearly charged rotating black hole generalizing the Kerr-Newman spacetime~\cite{Garcia-Diaz:2021bao,*DiazGarcia:2022jpc,Ayon-Beato:2022dwg}. The main hypothesis is that we are able to choose a null tetrad for the spacetime metric~\cite{Plebanski:1970}
\begin{equation}
g=2e^1\otimes_\text{s} e^2+2e^3\otimes_\text{s} e^4,
\end{equation}
that is aligned along the common eigenvectors of the electromagnetic fields, meaning
\begin{equation}
F+\ri\star P=(D+\ri B) e^1\wedge e^2+(E+\ri H) e^3\wedge e^4. \label{eq:aligned}
\end{equation}
Let us remark that the first pair of tetrads is composed of complex conjugates, while, the last pair of one-forms is real. Moreover, we assume throughout that the electromagnetic system is algebraically general. Which is to say, the real Lorentz invariants $E$, $B$, $D$, and $H$ are not all zero at the same time. Notice that these invariants are eigenvalues of the null eigenvectors of the electromagnetic fields and they are related to the standard invariants by
\begin{subequations}
\begin{align}
\sF+\ri\sG&=-\frac{1}{2}(E+\ri B)^2, \\
\sP+\ri\sQ&=-\frac{1}{2}(D+\ri H)^2. \label{eq:PQDH}
\end{align}
\end{subequations}
Accordingly, this relation defines the reparameterization $\sH(\sP,\sQ)=\sH(D,H)$ which, in turn, modifies the constitutive relations \eqref{eq:CR} to
\begin{equation}
E+\ri B=(-\partial_D+\ri\partial_H)\sH. \label{eq:CRH}
\end{equation}

This alternative formulation is particularly useful to study electromagnetic theories with duality rotation invariance \cite{Salazar:1987ap}. To see this, let us first define the partial Legendre transformation introduced in \cite{Salazar:1987ap} 
\begin{equation}
    \sM^{+}(D,B) = BH - \sH(D,H), \label{eq:Mplus}
\end{equation}
for which the constitutive relations are rewritten as
\begin{equation}
E+\ri H=(\partial_D+\ri\partial_B)\sM^{+}. \label{eq:CRM}
\end{equation}
For all theories formulated in this way, infinitesimal duality rotation symmetry is encoded by the differential equation $(-B\partial_D+D\partial_B)\sM^{+}=0$ \cite{Ayon-Beato:2024vph}, whose general solution is
\begin{equation}
    \sM^{+}=\sM^{+}\left(\frac{D^2+B^2}{2}\right).
\end{equation}
In other words, duality invariant electrodynamics are described by functions of a single real variable, as was first characterized in \cite{Salazar:1987ap}. In other words, symmetry under duality transformations or lack thereof is always evident in this Legendre dual formulation.

Taking into account \eqref{eq:PQDH}, the Born-Infeld-ModMax theory \eqref{eq:BIMM} is recast into the form
\begin{equation}
    \sH = b^2-\sqrt{(b^2+e^{-\gamma}D^2)(b^2-e^{\gamma}H^2)}.
\end{equation}
Moreover, upon the partial Legendre transform \eqref{eq:Mplus} the theory becomes
\begin{equation}
    \sM^{+} = b^2\sqrt{1+\frac{e^{-\gamma}(D^2+B^2)}{b^2}}-b^2,
\end{equation}
which is manifestly duality invariant~\cite{Salazar:1987ap}. The constitutive relations \eqref{eq:CRM} corresponding to the Born-Infeld-ModMax becomes 
\begin{subequations} \label{eq:CRBIMM}
    \begin{align}
    E &= \frac{e^{-\gamma}D}{\sqrt{1+e^{-\gamma}(D^2+B^2)/b^2}},\\
    H &= \frac{e^{-\gamma}B}{\sqrt{1+e^{-\gamma}(D^2+B^2)/b^2}}.
    \end{align}
\end{subequations}

Since our purpose is to derive a nonlinear extension of the Lemos-Zanchin black hole~\cite{Lemos:1995cm} then it is reasonable to consider a metric that is manifestly circular and possesses its spacetime symmetries
\begin{subequations}
\begin{align}
 \rd s^2 &= -\frac{\Delta}{r^2}(\Xi\rd t-a\rd\phi)^2 + \frac{r^2\rd r^2}{\Delta}+\frac{r^2}{l^2}\rd z^2 \notag\\
&\phantom{=}\
+ r^2\left(\frac{a}{l^2}\rd t-\Xi\rd\phi\right)^2.
\label{eq:g_sep}
\end{align}
This is just metric \eqref{eq:BLmetric} with some yet undetermined function $\Delta(r)$. Notice that we are using the same Boyer-Lindquist type coordinates but have removed the tildes for simplicity. Furthermore, it is arguable that there exists a common gauge in which the vector potentials are
\begin{align}
    A &= A_t(r,z)\rd t + A_\phi(r,z)\rd \phi,\\
    A^{*} &= A^{*}_t(r,z)\rd t + A^{*}_\phi(r,z)\rd \phi.
\end{align}
\end{subequations} 

Metric \eqref{eq:g_sep} has associated the following null tetrad
\begin{subequations} \label{eq:tetrad}
    \begin{align}
        e^1 &= \frac{1}{\sqrt{2}}\left[-r\left(\frac{a}{l^2}\rd t -\Xi\rd \phi\right)+\ri \frac{r}{l}\rd z\right], \\
        e^2 &= \frac{1}{\sqrt{2}}\left[-r\left(\frac{a}{l^2}\rd t -\Xi\rd \phi\right)-\ri \frac{r}{l}\rd z\right], \\ 
        e^3 &= \frac{1}{\sqrt{2}}\left[\frac{r}{\sqrt{\Delta}}\rd r-\frac{\sqrt{\Delta}}{r}\left(\Xi\rd t -a\rd  \phi\right)\right], \\ 
        e^4 &= \frac{1}{\sqrt{2}}\left[\frac{r}{\sqrt{\Delta}}\rd r+\frac{\sqrt{\Delta}}{r}\left(\Xi\rd t -a\rd \phi\right)\right].
    \end{align}
\end{subequations}
Writing the field strengths from the above vector potentials in this basis and imposing the alignment condition \eqref{eq:aligned} imply that
\begin{subequations} \label{eq:alignmentcondition}
    \begin{align}
    \frac{1}{\Xi}\partial_r A_t= E &= -\frac{1}{a}\partial_r A_\phi,\\
    \frac{l^3}{a r^2}\partial_z A_t= B &= -\frac{l}{\Xi r^2}\partial_z A_\phi,\\
    \frac{1}{\Xi}\partial_r A^{*}_t= H &= -\frac{1}{a}\partial_r A^{*}_\phi,\\
    -\frac{l^3}{a r^2}\partial_z A^{*}_t= D &= \frac{l}{\Xi r^2}\partial_z A^{*}_\phi.
    \end{align}
\end{subequations}
Then, the direct consequence of the alignment is that all components of the vector potentials are sum separable, which we write as
\begin{subequations} \label{eq:separable}
    \begin{align}
    A_t(r,z) &= f(r) - h(z),\\
    A^{*}_t(r,z) &= - f^{*}(r) - h^{*}(z),\\
    A_\phi(r,z) &= - \frac{a}{\Xi} f(r) + \frac{\Xi l^2}{a} h(z),\\
    A^{*}_\phi(r,z) &= \frac{a}{\Xi} f^{*}(r) + \frac{\Xi l^2}{a} h^{*}(z).
    \end{align}
\end{subequations}
Notice that separability together with \eqref{eq:alignmentcondition} imply that $E=E(r)$ and $H=H(r)$ from which it follows ultimately that $D=D(r)$ and $B=B(r)$, since the constitutive relations \eqref{eq:CRBIMM} determine that
\begin{equation}
    D^2+B^2=\frac{e^{2\gamma}(E^2+H^2)}{1-e^{\gamma}(E^2+H^2)/b^2}.
\end{equation}
Consistency with \eqref{eq:alignmentcondition} then determines that the functions $h$ and $h^{*}$ must be linear. Upon this deduction, we write the separation constants conveniently as
\begin{subequations}
    \begin{align}
    \frac{\rd h^{*}}{\rd z}=-\frac{aq}{\Xi l^2},\\
    \frac{\rd h}{\rd z}=-\frac{ap}{\Xi l^2},
    \end{align}
\end{subequations}
a choice that preserves the notation of the previous section. The constitutive relations \eqref{eq:CRBIMM} now establish that
\begin{subequations}
\begin{align}
\frac{\rd f}{\rd r}=-\frac{e^{-\gamma}ql}{\sqrt{r^4+e^{-\gamma}(p^2+q^2)l^2/\Xi^2b^2}},\\
\frac{\rd f^{*}}{\rd r}=-\frac{e^{-\gamma}pl}{\sqrt{r^4+e^{-\gamma}(p^2+q^2)l^2/\Xi^2b^2}}.
\end{align}
\end{subequations}
giving rise to the same conditions \eqref{eq:CR2Ss} that determines the electromagnetic profiles of the previous section and in turns finally lead to solution \eqref{eq:sol}.

Thus, our analysis showcases that the alignment approach is also applicable to systems with cylindrical symmetry, encompassing them together with axisymmetric spacetimes, and complementing its original purpose~\cite{Garcia-Diaz:2021bao,*DiazGarcia:2022jpc} in the process of generalizing the dyonic version of the Kerr-Newman black hole~\cite{Demianski:1966}.

\section{Conclusions}

In this work, we have investigated rotating cylindrical black holes in General Relativity coupled to the two-parameter Born-Infeld--ModMax nonlinear electrodynamics. Our analysis was carried out from two complementary perspectives. First, by employing the recently proposed dyonic extension of the Kerr-Schild ansatz, and second, through the alignment formalism based on null tetrads adapted to the electromagnetic eigenvectors. Remarkably, both approaches lead consistently to the same class of exact nonlinearly charged rotating black holes with cylindrical horizon topology. Our solution directly recovers several benchmarks. The static limit $a=0$ with $\gamma=0$ yields the Born-Infeld planar black hole \cite{GarciaD:1984xrg}, while its conformal limit $b\to\infty$ gives rise to a cylindrical ModMax charged black hole whose particular purely electrical case $p=0$ was given in \cite{Bakhtiarizadeh:2023mhk}.

The analysis also highlights the advantages of both methods. On the one hand, the dyonic Kerr-Schild construction provides a direct geometric route toward rotating solutions and naturally incorporates electric and magnetic sectors simultaneously. On the other hand, the alignment approach proves flexible enough to accommodate general nonlinear constitutive relations in the cylindrical context, a situation seeming to be very restrictive for axisymmetric systems \cite{Ayon-Beato:2022dwg}. The agreement between both derivations strongly supports the robustness of the resulting geometry.

Several interesting directions emerge from the present work. A natural continuation would be to extend the analysis to higher-dimensional spacetimes. Since higher-dimensional charged rotating black holes in any electrodynamics remain largely unexplored, cylindrical configurations may provide an appropriate starting point toward more general Myers--Perry-type nonlinearly charged solutions. Another interesting avenue concerns the thermodynamics of these solutions and, in particular, the validity of the first law of black hole thermodynamics. It would be interesting to investigate whether the conserved charges satisfy the first law and to explore the possible emergence of modified Smarr relations. In this regard, the interplay between nonlinear electrodynamics, duality invariance, and AdS asymptotics may give rise to interesting thermodynamic structures. A systematic analysis of these questions would constitute a natural direction for further investigation. It would also be worthwhile to study holographic aspects of these black holes, especially in connection with the role of $T\bar{T}$ deformations and those in the dual field theory description. Finally, given the growing interest in ringdown physics and nonlinear electromagnetic effects, studying perturbations around these backgrounds may reveal characteristic signatures associated with the deformation parameters $(b,\gamma)$.

\section*{Acknowledgments}
D.F.-A. acknowledges financial
support from SECIHTI through a postdoctoral research
grant. The work of M.~H. is partially supported by
FONDECYT grant 1260479.

\bibliographystyle{apsrev4-2}

\end{document}